\documentclass[a4]{oapaper}        
\usepackage{graphicx}
\usepackage{tikz}
\usetikzlibrary{decorations.pathmorphing}
\usepackage{array}
\usepackage{tabularx}
\begin{document}

\title{What is detected when gravitational waves are detected? The schematised observer and the empirical meaning of theories}

\author{Antonio Ferreiro$^{1,\ast}$}

\affil{$^{1}$Descartes Centre for the History and Philosophy of the Sciences and the Humanities, Utrecht University}
\affil{$^\ast$Corresponding author: Antonio Ferreiro; \email{a.e.ferreirodeaguiar@uu.nl}}

\begin{abstract}
What does it mean to say that LIGO has detected a gravitational wave produced by the
merger of two black holes? On the standard view, the empirical meaning of a theoretical
concept is fixed by the theory together with a formal schematised observer, while
methodology serves only the evidence. I argue that this does not saturate it: applying
``gravitational wave'' to an actual apparatus while preserving its formal meaning
requires experimental methodology, namely the \emph{tolerance} of the apparatus and a \emph{signal-environment split}, without which what is detected is at most a
variation in the length of the arms. I therefore defend a material empirical meaning of
the term, given by a schematised observer that includes methodology. The split, on which
the theory states no bound, belongs to this meaning; the tolerance is \emph{neutralised}, but it
grounds the meaning on the observers that actually secure the conditions of the claim and
gives content to a notion of \emph{scale}. Since a gravitational wave is defined by an idealisation, I further propose a definition of idealisation, as a model that removes a condition of the target system together with the methodology it would require; it acquires material empirical meaning only when demoted, that is, identified with an approximation of the target.
\end{abstract}

\maketitle

\section{Introduction}
\label{sec:intro}

On 14 September 2015, the two LIGO detectors, in Hanford and Livingston, registered within
seven milliseconds of each other a signal that changed the length of their four-kilometre
arms by about one part in $10^{21}$ \citep{LIGO2016}. It was announced as the first
detection of gravitational waves emitted by the merger of two black holes more than a
billion light years away.

The detection came a century after Einstein first described gravitational waves, a
century in which whether the theory predicted such waves at all was the subject of a long
and contested history \citep{Kennefick2007}. For decades it was unclear which of the wave-like solutions
of the linearised equations were physical. Eddington showed that some of them were
artefacts of the coordinates, which propagate, as he put it, with ``the speed of
thought'' \citep{Eddington1922}, and in 1936 Einstein and Rosen concluded, for a time, that
gravitational waves do not exist at all. The difficulty was that General Relativity has
no preferred coordinates in which to say that a field is far from its source or that it
moves outwards. It was resolved in the early 1960s by Bondi, Sachs, Penrose and others:
an \emph{isolated} source, alone in a spacetime that is otherwise empty and becomes flat
far from it; a new region, \emph{null infinity}, reached in the limit of infinite
distance along outgoing light rays; and the part of the curvature that survives in that
limit, which is the radiation of the source. A gravitational wave is thereby defined
rigorously and invariantly, but at the cost of abstract mathematical tools which, read
literally, describe a fictitious spacetime and a source alone in an otherwise empty
universe.

On the experimental side, the details are no less complex. The signal LIGO seeks is
buried in noise: gravitational, seismic, thermal and quantum fluctuations move the mirrors more than any
wave does, and for most events the signal is found only by filtering the data against
templates computed from the theory \citep{Collins2017}. To identify the
output of the instrument with a wave, the data must be modelled as signal plus noise,
with a statistical model of the noise, and the other gravitational effects at the
detector must be assigned to that noise. Only then can the signal be identified with a
theory model, that model interpreted as a gravitational wave emitted by the merger of a
black hole binary, and evidence claimed for it.

The path from the formal definition to the output of the detector thus passes through
many operations, mathematical and experimental. The question is whether, and how, the formal
meaning of ``gravitational wave'' survives this path: what it takes for the term, as the
theory defines it, to apply to the apparatus. This is the question of the title:
\emph{when a gravitational wave is detected, what is detected?}

To answer this question I first need to say how a theory can, in its own terms, yield
empirical claims. At the Chapel Hill conference of 1957, Pirani proposed that a wave be
identified by an observer, through the relative acceleration of freely falling particles,
the geodesic deviation that still defines the response of a detector today
\citep{Pirani:1956, DeWitt1957}. This is an instance of what \citet{Stein1994} called
schematising the observer. Writing of Newtonian astronomy, Stein argued that observations
cannot be deduced within a physical theory, since that would require a theory of the
observer, of light and of the instrument; the principal difficulty is therefore ``how to
get the laboratory inside the theory'' \citep[p.~638]{Stein1994}. Experimental physics is
treated separately, as ``partly an art''; what connects it with the theory is the
possibility of representing the observer ``schematically'' within the theory's
mathematical structure \citep[pp.~649--650]{Stein1994}. Pirani's particles are such an
observer: stated entirely in the terms of the theory, they say what an observer would
register when a wave passes, a change in the separation of two bodies. I call this
\emph{formal empirical meaning}. It makes reference to the theory alone, and it gives the
gravitational wave a content in terms of what a schematised observer would register.

On the standard view, the next step is empirical adequacy. The output of the instrument,
structured into a model of the data \citep{Suppes1962}, is to be embedded in the
schematised theory model; a theory is empirically adequate ``if it has some model such
that all appearances are isomorphic to empirical substructures of that model''
\citep[p.~64]{vanFraassen1980}, and the success of the embedding is the evidence for the
theory model. This is exactly how an idealised Michelson interferometer works
(\S\ref{sec:michelson}): the data model is the fractional change in the length of the
arms, and the schematised observer says what this change is when a wave passes.
Methodology enters only here, with an epistemic task: to build the data model, to
establish that the conditions of the theory are met, and to work out the evidence.
Formal empirical meaning and epistemology thus part ways. The first is fixed by the
theory and its schematised observer; the second by the practice that tests it.

\citet{curiel2020schematizingobserverepistemiccontent}, taking up Stein's observation, has
argued that this separation cannot be maintained. To apply a theory to a material system,
its constraints must be satisfied;\footnote{These are the kinematical constraints of the
theory \citep{curiel2020schematizingobserverepistemiccontent}.} but the theory cannot give
them a truth value. Whether they are satisfied can be asserted only relative to the
apparatus that probes the system, to the accuracy fixed by its experimental techniques.
Where a theory applies therefore cannot be determined by its formalism alone, and must be
part of its semantics: the semantics of a theory is founded on its epistemology and
methodology. Curiel's argument concerns the content of a theory as a whole. I follow his
line for a single concept, applied to a single apparatus: which elements of methodology
are needed for ``gravitational wave'' to apply to LIGO while keeping its formal meaning,
and how each of them enters what the term means there.

I argue that, for ``gravitational wave'' at LIGO, the separation fails. The standard view
works for an idealised interferometer, in which the wave is the only field at the detector
and a formal schematised observer suffices. It does not work for the actual experiment.
To apply the term to LIGO while keeping its formal meaning, two elements of experimental
methodology are required: the \emph{tolerance} of the apparatus, relative to which the
conditions under which the models of the theory apply acquire truth values; and a
\emph{signal--environment split}, which separates the wave of the binary from the other
gravitational effects at the detector, a step that the theory cannot license. Both can be
placed on the side of the data, as an empiricist will do, but then what is detected is at
most a variation in the length of the arms, whereas LIGO reported a gravitational wave
emitted by two black holes of given masses, at a given distance. For Stein, a theory that
could not be systematically connected with observation could not be understood ``as
anything but a purely mathematical structure'' \citep[p.~638]{Stein1994}; if
``gravitational wave'' is to be a term of a physical theory, it must have content at the
apparatus to which it is applied. I therefore develop a \emph{material empirical
meaning} of the term, given by a schematised observer that includes methodology, and I
say which elements of methodology belong to it and which do not. Since a gravitational wave
is defined through an idealisation, the radiation of an isolated source at null infinity,
the account also bears on how idealisations enter empirical claims: an idealisation, I
propose, acquires material empirical meaning only when it is \emph{demoted}, that is,
identified with an approximation of the target.

In \S\ref{sec:standard} I present the formal meaning of a gravitational wave. In
\S\ref{sec:detection} I show that a formal schematised observer suffices for an idealised
interferometer, but not for LIGO. In \S\ref{sec:semanticsview} I develop material
empirical meaning. In \S\ref{sec:idealisations} I examine the role of idealisations in
the detection claim, and reconstruct \citeauthor{Norton:2012}'s \citeyearpar{Norton:2012}
distinction between approximation and idealisation in these terms.
\S\ref{sec:conclusions} concludes.

\section{What is a gravitational wave? The formal meaning}\label{sec:standard}

I give two definitions of a gravitational wave, the asymptotic and the far-zone definition, relying on the standard literature on gravitational-wave physics. The point to be defended is that General Relativity provides a definition of a gravitational wave, and a theory model, given only the mathematical formalism, together with a chain of relations between them whose errors the theory itself bounds.

\subsection{The asymptotic definition of gravitational waves}
\label{sec:asymptotic}

General Relativity is taken to be here the set $\langle M, g_{ab}, T^{ab}\rangle$ satisfying
\begin{equation}\label{eq:einstein}
  R_{ab} - \tfrac12 R\, g_{ab} = 8\pi T_{ab}, \qquad \nabla_a T^{ab} = 0,
\end{equation}
and a solution of these equations is a model of the theory. Nothing in
\eqref{eq:einstein} says which solutions, or which parts of a solution, are
gravitational waves: all models are defined on an equal footing. The notion of
gravitational wave is borrowed from electromagnetism, where the radiative part of the
field is separated from the Coulombic part only far from the source
\citep{Gomes:2023xda}. In General Relativity this is more involved, since there is no
preferred coordinate system in which to say that a point is far away or that a field
moves outwards, and these notions must be characterised geometrically. The asymptotic definition, due to Bondi, Sachs, Penrose and others, does so by taking
the source to be \emph{isolated}: alone in a spacetime that is otherwise empty and that
becomes flat sufficiently fast far from it, i.e.\ \emph{asymptotically flat}. In this case, there is a new region,
\emph{null infinity} $\mathscr{I}^+$, reached in the limit of infinite distance along
outgoing light rays. As will be seen, it is in this region that the gravitational wave can be defined consistently and geometrically. Here I follow
\citet{DAmbrosio:2022}.

Near $\mathscr{I}^+$ one uses coordinates adapted to the outgoing light rays. A
retarded time $u$ (in Minkowski spacetime, $u = t-r$), constant on each outgoing light cone, labels the time at which its
rays leave the source; the angles $(\vartheta,\varphi)$ label the rays within a cone;
and $r$ is a radial parameter along each ray, with $\mathscr{I}^+$ at $r\to\infty$.
Null infinity is then coordinatised by $(u,\vartheta,\varphi)$.

To extract the radiative part of the field, one decomposes the Weyl tensor $C_{abcd}$,
the part of the curvature $R_{abcd}$ not fixed locally by matter, along a \emph{null tetrad}: a
reference frame at each point, two of whose vectors, $l^a$ and $n^a$, lie along light
rays, while the complex vectors $m^a$ and $\bar m^a$ span the plane transverse to them.
The tetrad is adapted to the coordinates when $l^a$ is tangent to the outgoing rays and
$m^a$, $\bar m^a$ are tangent to the spheres of constant $u$ and $r$. Projecting the
Weyl tensor onto the tetrad yields five complex numbers, the Newman--Penrose scalars
$\psi_0,\ldots,\psi_4$, which together contain its ten independent components. The one
of interest is
\begin{equation}\label{eq:psi4}
  \psi_4 = C_{abcd}\,n^a\bar m^b n^c\bar m^d ,
\end{equation}
which, for the adapted tetrad, collects the components of the curvature that stretch and
squeeze the plane transverse to the outgoing rays, as an outgoing wave does. Given the
field equations and asymptotic flatness, the scalars fall off at different rates along
an outgoing ray (the peeling property): $\psi_4$ as $1/r$, while $\psi_2$, which carries
the Coulombic part of the field, falls off as $1/r^3$. What survives at infinity is
\begin{equation}\label{eq:psi4limit}
  \psi_4^0(u,\vartheta,\varphi) = \lim_{r\to\infty} r\,\psi_4 ,
\end{equation}
the limit taken along each outgoing ray. Going to infinity acts as a filter that lets
through only the radiative part: $\psi_4^0$ is not the value of the curvature at any
point, but the coefficient of its $1/r$ fall-off along each ray. The \emph{asymptotic definition} is thus: a gravitational wave is the radiation field of
an isolated system at null infinity, a non-vanishing
$\psi_4^0(u,\vartheta,\varphi)$. This definition is exact in the
full theory, as long as spacetime is asymptotically flat, and it is well defined for a
strong-field source such as a coalescing binary, however $\psi_4^0$ is
computed.\footnote{\label{fn:bracket}My treatment of the theory side is not
exhaustive, and several steps are bracketed: the extension to a universe with a
positive cosmological constant, the propagation of the wave over cosmological
distances, and the methods by which the waveform of a binary is computed. That
asymptotic flatness, and with it the isolated source, is itself an idealisation is the
subject of \S\ref{sec:idealisations}.}

If the notion is to have empirical meaning, so that a claim of the form ``we have
detected a gravitational wave'' can be made, the definition is not enough: it describes
the field infinitely far from the source, while every apparatus measures at a finite
distance from it.\footnote{At a finite distance $\psi_4$ also depends on the choice of
tetrad: changing the tetrad mixes the Newman--Penrose scalars, so that the Coulombic
part of the field can contaminate $\psi_4$, and nothing in a generic spacetime singles
out a tetrad adapted to the outgoing radiation \citep{DAmbrosio:2022}.} This gap can be
addressed within the theory, by a notion of wave at a finite distance from its source,
available where the field is weak: the \emph{far-zone definition}.

\subsection{The far-zone definition}
\label{sec:farzone}

Where the field is weak, the metric can be written, on a region $U$ of spacetime, as
\begin{equation}\label{eq:split}
  g_{ab} = \eta_{ab} + h_{ab},
\end{equation}
with $\eta_{ab}$ flat and the components of $h_{ab}$ small in some inertial frame of
$\eta_{ab}$, keeping only terms linear in $h_{ab}$. I work in the Lorenz gauge,
$\partial^\mu\bar h_{\mu\nu}=0$, with $\bar h_{\mu\nu} = h_{\mu\nu} -
\tfrac12\eta_{\mu\nu}h$. From here on the flat metric is used explicitly: it supplies
the inertial frames in which $h_{ab}$ is small, the derivative operator $\partial_a$,
the wave operator $\Box$, and the light cones along which retarded time is defined.

Consider an isolated source. In the region where the field is weak, the field it
generates is the retarded solution
\begin{equation}\label{eq:retarded}
  \bar h_{\mu\nu}(t,\mathbf{x}) = 4\int \mathrm{d}^3x'\,
  \frac{\tau_{\mu\nu}(t-|\mathbf{x}-\mathbf{x}'|,\mathbf{x}')}{|\mathbf{x}-\mathbf{x}'|},
\end{equation}
where $\tau_{\mu\nu}$ is the effective stress-energy of the source, its matter together
with its own gravitational field.\footnote{In the Landau--Lifshitz formulation, in harmonic gauge, the Einstein
equations take this form exactly, with $\tau^{\mu\nu}$ built from the matter
stress-energy and the Landau--Lifshitz pseudotensor
\citep{LandauLifshitz:1975,Maggiore:2007ulw}; since $\tau^{\mu\nu}$ is conserved, the
source may be bound by its own gravity, as a binary is \citep[\S4.2]{Flanagan:2005yc}.
Equation \eqref{eq:retarded} is then exact but implicit; how it is solved is not my
concern here (see n.~\ref{fn:bracket}).} The field inside the source may be strong; the source enters the
region of weak field only through $\tau_{\mu\nu}$. Let $d$ be the size of the source and
$\lambda$ the reduced wavelength of its radiation, and take a chart centred on the
source, with $r=|\mathbf{x}|$ and $\hat n = \mathbf{x}/r$. For $r\gg d$
one has \citep[\S3.1]{Maggiore:2007ulw}
\begin{equation}\label{eq:farfield}
  \bar h_{ij}(t,\mathbf{x}) = \frac{4}{r}\int \mathrm{d}^3x'\,
  \tau_{ij}(u+\hat n\cdot\mathbf{x}',\mathbf{x}')\,\Bigl[1+O\bigl(\tfrac{d}{r}\bigr)\Bigr],
  \qquad u = t-r .
\end{equation}
For $r\gg\lambda$, the radiative part of the field is extracted by a local, algebraic
projection onto the plane transverse to $\hat n$,
\begin{equation}\label{eq:tt}
  h^{\mathrm{tt}}_{ij} = \Lambda_{ij,kl}(\hat n)\, \bar h_{kl},\qquad
  \Lambda_{ij,kl} = P_{ik}P_{jl} - \tfrac12 P_{ij}P_{kl},\qquad
  P_{ij} = \delta_{ij} - n_i n_j ,
\end{equation}
which removes the trace, so that it makes no difference whether it acts on $h_{kl}$ or
$\bar h_{kl}$. The result is
\begin{equation}\label{eq:oneoverr}
  h^{\mathrm{tt}}_{ij}(t,\mathbf{x}) = \frac{f_{ij}(u,\hat n)}{r}
  \Bigl[1+O\bigl(\tfrac{d}{r},\tfrac{\lambda}{r}\bigr)\Bigr],
  \qquad
  f_{ij} = 4\,\Lambda_{ij,kl}(\hat n)\int \mathrm{d}^3x'\,
  \tau_{kl}(u+\hat n\cdot\mathbf{x}',\mathbf{x}').
\end{equation}

Keeping $d$ and $\lambda$ fixed, $f_{ij}$ can also be obtained from $h^{\mathrm{tt}}_{ij}$ as a limit,
\begin{equation}\label{eq:flimit}
    f_{ij} = \lim_{r\to\infty} r\,h^{\mathrm{tt}}_{ij},
\end{equation}
taken along outgoing light rays, at fixed $u$ and $\hat n$. This relates $h^{\mathrm{tt}}_{ij}$ to the formal definition \eqref{eq:psi4limit}. Near $\mathscr{I}^+$ every
asymptotically flat spacetime has a weak field, so \eqref{eq:split} holds there whatever
the source, and $\psi_4$ can be computed from $h^{\mathrm{tt}}_{ij}$. With the tetrad
vectors $m^a$, $\bar m^a$, tangent to the spheres around the source, as the polarisation
basis, so that $h_+$ and $h_\times$ are the components of $h^{\mathrm{tt}}_{ij}$ in the
plane transverse to $\hat n$, this yields \citep[eq.~8.4]{DAmbrosio:2022}, at a finite
distance,
\begin{equation}\label{eq:identity}
  \psi_4^0 = -\frac{r}{2}\,\partial_u^2\bigl(h^{\mathrm{tt}}_{ij}\,\bar m^i\bar m^j\bigr)
  \Bigl[1+O\bigl(\tfrac{d}{r},\tfrac{\lambda}{r}\bigr)\Bigr]
  = -\frac{r}{2}\,\bigl(\ddot h_+ - i\,\ddot h_\times\bigr)
  \Bigl[1+O\bigl(\tfrac{d}{r},\tfrac{\lambda}{r}\bigr)\Bigr].
\end{equation}
Since $f_{ij}$ is generated by $\tau_{\mu\nu}$, the identity holds for the
self-gravitating sources whose radiation the asymptotic definition characterises. A
determination of $h^{\mathrm{tt}}_{ij}$ at a
finite distance, up to corrections of order $d/r$ and $\lambda/r$, is therefore a determination of $\psi_4^0$. I call this the \emph{far-zone definition}: a gravitational wave
emitted by an isolated source is, at a finite distance $r$, the field $h^{\mathrm{tt}}_{ij}$, up to
corrections that vanish with $d/r$ and $\lambda/r$. A determination of $h_{+,\times}$ at a finite distance is thus a determination of the
gravitational wave as the asymptotic definition defines it. This allows the theory model of
the detection claim examined in \S\ref{sec:detection} to be stated.

\paragraph{Theory model}\label{sec:theorymodel}
For a coalescing binary of masses $m_{1,2}$ and spins $\vec\chi_{1,2}$, the theory model
is the radiation field at null infinity, $\psi_4^0(u,\vartheta,\varphi;\theta_{\mathrm{int}})$,
with $\theta_{\mathrm{int}} = (m_1,m_2,\vec\chi_1,\vec\chi_2)$ the \emph{intrinsic}
parameters of the binary. By \eqref{eq:identity}, it is given at a finite distance by
the pair of polarisations
\begin{equation}\label{eq:modes}
  h_{+,\times}(u, r, \hat n;\theta_{\mathrm{int}})
  = \frac{f_{+,\times}(u,\hat n;\theta_{\mathrm{int}})}{r}
  \Bigl[1+O\bigl(\tfrac{d}{r},\tfrac{\lambda}{r}\bigr)\Bigr].
\end{equation}
For a detector at a distance $D$ from the source, the polarisations are evaluated at
$r = D$, with corrections of order $d/D$ and $\lambda/D$.

\section{Anatomy of gravitational-wave detection}
\label{sec:detection}

To claim that an entity $X$ has been detected, the observer must be schematised: a model of
the apparatus must be introduced in the theory, so that the theory says what the apparatus
would register were $X$ present. Following \citet{Stein1994}, I first take the schematised
observer to be formal, stated in the terms of the theory, and write it $S_{\mathrm f}$.
I write $T_m\otimes S_{\mathrm f}$ for the composition of a theory model with a schematised
observer. The result is a structure that is to be matched with the data model, and I
reserve the word \emph{identification} for this matching. I show that
$S_{\mathrm f}$ suffices for an idealised interferometer (\S\ref{sec:michelson}), and
that LIGO requires, besides it, elements fixed by experimental practice, which I call
\emph{experimental methodology} (\S\S\ref{sec:ligo}--\ref{sec:evidence}).

\subsection{The schematised observer: an idealised interferometer}
\label{sec:michelson}

\begin{figure}[h]
\centering
\begin{tikzpicture}[>=stealth, font=\small]
\begin{scope}
  \draw[gray!60, dashed] (0,0) circle (1.3);
  \draw[thick, gray] (0,0) ellipse (1.55 and 1.09);
  \foreach \a in {0,30,...,330}{
    \fill (\a:1.55 and 1.09) circle (1.6pt);
  }
  \fill (0,0) circle (2pt);
  \draw[->, thick] (0,0) -- (30:1.55 and 1.09) node[above right=-1pt] {$\xi^i$};
  \draw[->, thick, blue!70!black] (0,0) -- (30:0.78 and 0.55);
  \node[blue!70!black] at (0.25,0.5) {$\hat a$};
  \draw (-1.55,1.35) circle (4pt); \fill (-1.55,1.35) circle (1.2pt);
  \node[right] at (-1.4,1.35) {$\hat n$};
  \node at (0,-2.95) {(a) free test masses};
\end{scope}
\begin{scope}[xshift=4.3cm, yshift=-1.0cm]
  \draw[fill=gray!20] (-1.5,-0.2) rectangle (-0.9,0.2);
  \node[below] at (-1.2,-0.2) {laser};
  \draw[very thick] (-0.18,-0.18) -- (0.18,0.18);
  \draw[red!70!black, semithick] (-0.9,0) -- (2.6,0);
  \draw[red!70!black, semithick] (0,0) -- (0,2.6);
  \draw[red!70!black, semithick] (0,0) -- (0,-0.8);
  \draw[fill=gray!20] (-0.2,-1.1) rectangle (0.2,-0.8);
  \node[below] at (0,-1.1) {output $P(t)$};
  \fill (2.7,0) circle (2.5pt);
  \fill (0,2.7) circle (2.5pt);
  \draw[thick] (2.85,-0.3) -- (2.85,0.3);
  \draw[thick] (-0.3,2.85) -- (0.3,2.85);
  \draw[->, thick, blue!70!black] (0.35,0.35) -- (1.15,0.35) node[above] {$\hat a=\hat x$};
  \draw[->, thick, blue!70!black] (0.35,0.35) -- (0.35,1.15) node[right] {$\hat a=\hat y$};
  \draw[<->] (2.45,-0.35) -- (3.05,-0.35) node[below=1pt, midway] {$\delta L_x$};
  \draw[<->] (-0.35,2.45) -- (-0.35,3.05) node[left=1pt, midway] {$\delta L_y$};
  \node at (1.4,0.0) [below=2pt] {$L$};
  \node at (0,1.4) [left=2pt] {$L$};
  \node at (1.2,-1.95) {(b) Michelson interferometer};
\end{scope}
\end{tikzpicture}
\caption{(a) The primitive schematised observer: a ring of freely falling test masses,
initially on the dashed circle, deformed by a wave travelling along $\hat n$, out of the
page, with $+$ polarisation. A separation $\xi^i$ along $\hat a$ changes according to
\eqref{eq:primitive}. (b) The Michelson interferometer: the end mirrors are the test
masses, the arms the separations, with $\hat a=\hat x$ and $\hat a=\hat y$, and the output
registers the difference $\delta L_x-\delta L_y$.}
\label{fig:observer}
\end{figure}
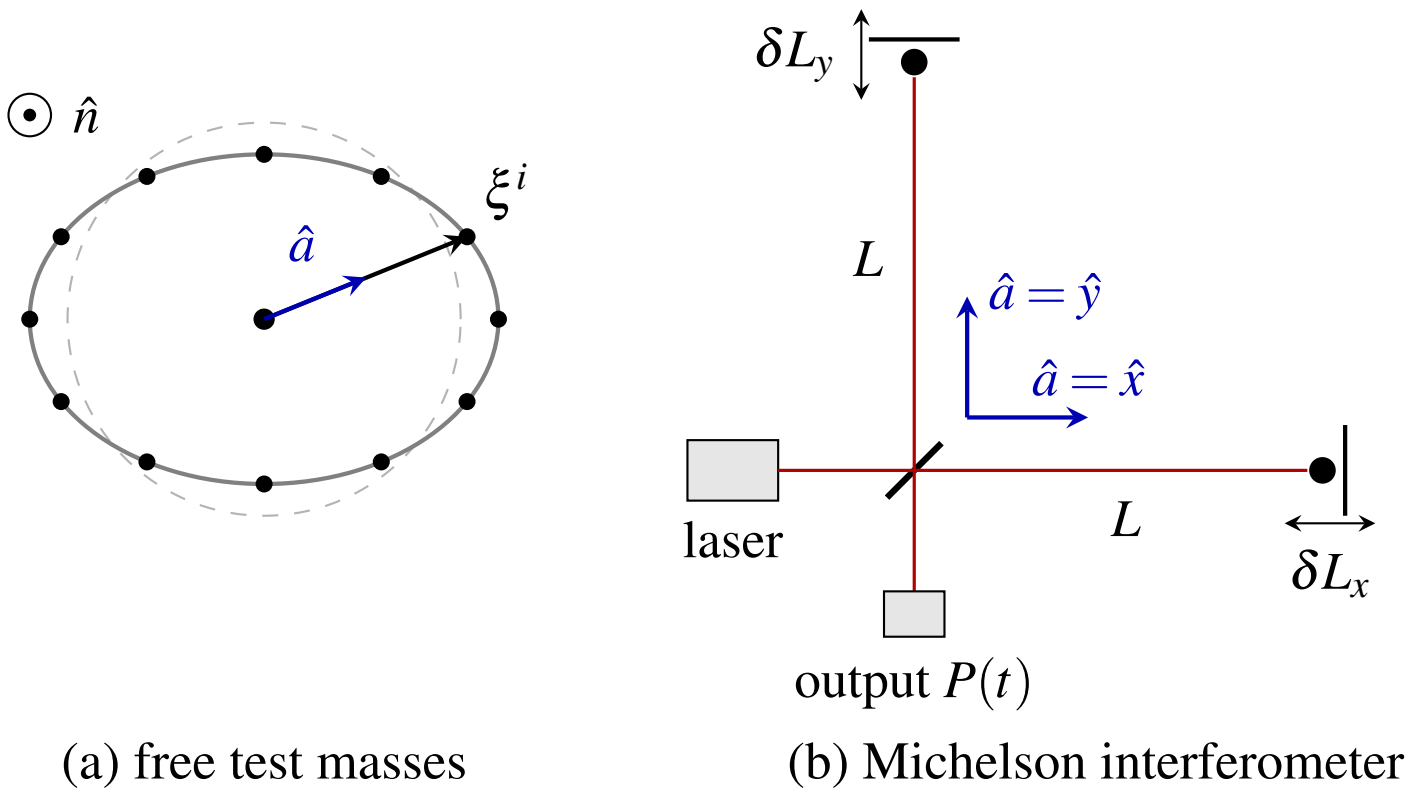

The theory model of \S\ref{sec:theorymodel} is represented at the detector by
$h_{ij}$,\footnote{From here on I drop the superscript $^{\mathrm{tt}}$.} and the
question is how to give it empirical content.
In its most primitive form, the schematised observer for a gravitational wave is a pair
of freely falling test masses.\footnote{They play the role that the lines of sight of
\citet{Stein1994} play for astronomy.} In a freely falling frame centred on one of them, their
separation $\xi^i$ (Fig.~\ref{fig:observer}a) obeys the equation of geodesic deviation,
\begin{equation}
  \ddot\xi^i = -R^i{}_{0j0}\,\xi^j ,
  \label{eq:geodev}
\end{equation}
so that a change in their separation measures a component of the curvature between them
\citep{Pirani:1956, Maggiore:2007ulw}. For a wave, $R_{i0j0} = -\tfrac12\ddot h_{ij}$,
and \eqref{eq:geodev} integrates to
\begin{equation}
  \frac{\delta\xi}{\xi} = \tfrac12\, h_{ij}\,\hat a^i\hat a^j ,
  \label{eq:primitive}
\end{equation}
with $\hat a$ the unit vector along the separation (Fig.~\ref{fig:observer}a). This is the
theory model composed with the schematised observer. It selects, out of the two
polarisations of the wave, the component along the direction joining the masses. This
observer comes with a \emph{domain of validity}: geodesic deviation treats the curvature
as uniform between the masses, which requires $\xi\ll\lambda$, with $\lambda$ the reduced
wavelength of the wave (\S\ref{sec:farzone}).

The observer can be extended to two pairs of test masses sharing one of them, along
perpendicular directions $\hat x$ and $\hat y$, at the same distance $L$. Each
separation changes according to \eqref{eq:primitive}, with $\xi = L$, and the difference
of the two changes is
\begin{equation}
  \frac{\Delta L}{L} \equiv \frac{\delta L_x - \delta L_y}{L}
  = D^{ij}h_{ij}
  = F_+\,h_+ + F_\times\,h_\times ,
  \qquad D^{ij} = \tfrac12\bigl(\hat x^i\hat x^j - \hat y^i\hat y^j\bigr),
  \label{eq:response}
\end{equation}
where $D^{ij}$ is the detector tensor and the antenna patterns
$F_{+,\times} = D^{ij}e^{+,\times}_{ij}$ depend on the direction of the wave and on the
orientation of its polarisation basis \citep{Maggiore:2007ulw}. The schematised observer
thus selects a single variable of the theory, a scalar combination of the two
polarisations, and its domain of validity now reads $L\ll\lambda$.

A Michelson interferometer realises this observer (Fig.~\ref{fig:observer}b). Light from
a laser is split into two perpendicular arms of length $L$, reflected by mirrors at their
ends, and recombined; the mirrors are the free test masses, and the arms the separations.
The output power depends on the phase difference between the two beams,
$\Delta\phi = 2\omega_{\mathrm{L}}(L_x - L_y)/c$, with $\omega_{\mathrm{L}}$ the angular frequency
of the laser, so that the interferometer measures the \emph{difference} in arm length.
Optics fixes how the power depends on the phase difference; linearised around the
operating point, the change in power is proportional to $\Delta L$, with a constant fixed
by calibration, by displacing the mirrors by known amounts. Dividing the output by it
yields the \emph{structured data model}, a time series $s(t) = \Delta L/L$.

The two sides meet in the variable that the schematised observer selects. The
identification is an equality of functions of time,
\begin{equation}
  s(t) = D^{ij}h_{ij}(t) .
  \label{eq:simpleid}
\end{equation}
This expression is then used to claim evidence for a gravitational wave: if the apparatus
measures the value given by the schematised theory model, one can say that a gravitational
wave has been detected. This is of course valid only for an idealised Michelson
interferometer, by which I mean one that does not include the effects of the
environment, to which LIGO is in fact sensitive. In the rest of the section I take these
into account. Before this, however, I highlight two considerations that will play a
pivotal role in \S\ref{sec:semanticsview}.

First, optics and calibration are needed to construct $s(t)$, but they do not appear in
\eqref{eq:simpleid}: the identification does not depend on how the relation between the
output of the experiment and the length variation described by the schematised observer
was ensured. I call this \emph{neutralisation by absence}: a number of operations have been
performed to arrive at a given relation, but they are absent from the relations that
participate in the identification on which the claim of evidence rests. I extend this
concept in \S\ref{sec:neutralisation}.

Second, the theory model already has conditions for its validity, $d/D\ll1$ and
$\lambda/D\ll1$, and the schematised observer has introduced a new one, $L\ll\lambda$.
The two have the same form. Just as the far-zone field holds up to corrections in $d/D$
and $\lambda/D$ \eqref{eq:modes}, the condition of the schematised observer can be read as
\begin{equation}\label{eq:responsecorr}
  \frac{\Delta L}{L} = D^{ij}h_{ij}\Bigl[1+O\bigl(\tfrac{L}{\lambda}\bigr)\Bigr].
\end{equation}
It is these expressions, not ``$\ll$'', that carry the content of the conditions: each
condition is the claim that the corrections in \eqref{eq:modes} and
\eqref{eq:responsecorr} can be neglected. The theory supplies the form of these
corrections, powers of the ratios $d/D$, $\lambda/D$ and $L/\lambda$, but not a
proposition true or false of a given experiment: it does not say when a correction can be
neglected. Read strictly, as the vanishing of the corrections, $L\ll\lambda$ is false of
every interferometer, and $\lambda/D\ll1$ of every detector at a finite distance; read
loosely, as the smallness of the corrections, each is vague, since nothing in General
Relativity says whether $10^{-2}$ or $10^{-4}$ is small.

A notion of smallness is provided by the apparatus: every identification has a
\emph{tolerance} $\epsilon$, fixed by the resolution of the apparatus, that is, by the threshold below
which differences in the structured data model are not resolved. With it the conditions
acquire truth conditions: for an apparatus of tolerance $\epsilon$, $L\ll\lambda$ is true
if and only if the corrections in \eqref{eq:responsecorr} lie below $\epsilon$, that is, if
and only if the apparatus cannot distinguish the response from its long-wavelength limit;
and likewise $d/D,\lambda/D\ll1$ is true if and only if the corrections in
\eqref{eq:modes} lie below $\epsilon$. The truth value is now relative to the actual
instrument, and no longer to the formal schematised observer alone.
If the corrections are of order $10^{-2}$, an apparatus that resolves differences of ten
per cent cannot see them, and for it the condition holds; one that resolves a tenth of a
per cent can, and for it the response must be computed beyond geodesic deviation. The
tolerance is the first element of experimental methodology the identification requires,
and in the idealised interferometer the only one (Table~\ref{tab:ligo}). Its role is
examined in \S\ref{sec:conditions}.

\subsection{LIGO in a nutshell}
\label{sec:ligo}

\begin{figure}[h]
\centering
\resizebox{0.65\linewidth}{!}{
\begin{tikzpicture}[>=stealth, font=\footnotesize,
  tm/.style={fill=gray!35, draw=black},
  ds/.style={blue!70!black},
  ns/.style={orange!85!black},
  gr/.style={green!45!black}]
\draw[fill=gray!20] (-0.6,-0.25) rectangle (0.4,0.25); \node at (-0.1,0) {laser};
\draw[very thick] (2.6,-0.35) -- (2.6,0.35);
\draw[very thick] (3.75,-0.3) -- (4.25,0.3);
\draw[tm] (5.0,-0.3) rectangle (5.15,0.3);
\draw[tm] (9.0,-0.3) rectangle (9.15,0.3);
\draw[tm] (3.7,0.85) rectangle (4.3,1.0);
\draw[tm] (3.7,4.6) rectangle (4.3,4.75);
\draw[very thick] (3.65,-0.85) -- (4.35,-0.85);
\draw[fill=gray!20] (3.75,-2.45) rectangle (4.25,-2.15);
\draw[red!75, thick] (0.4,0) -- (5.0,0);
\draw[red!75, very thick] (5.15,0) -- (9.0,0);
\draw[red!75, thick] (4,0) -- (4,0.85);
\draw[red!75, very thick] (4,1.0) -- (4,4.6);
\draw[red!75, thick] (4,0) -- (4,-2.15);
\draw[gray] (9.075,0.3) -- (9.075,0.9); \draw[gray] (8.75,0.9) -- (9.4,0.9);
\draw[gray] (4.3,4.675) -- (4.9,4.675); \draw[gray] (4.9,4.35) -- (4.9,5.0);
\draw[<->, gray] (5.15,-0.5) -- (9.0,-0.5) node[midway, below] {$L$};
\draw[<->, gray] (3.5,1.0) -- (3.5,4.6) node[midway, left] {$L$};
\node[ds, align=center] at (2.6,-0.85) {power\\recycling};
\node[ds, align=left, anchor=west] at (4.45,-0.85) {signal recycling};
\draw[ds, ->] (5.3,-1.5) -- (4.05,-1.5);
\node[ds, anchor=west] at (5.3,-1.5) {squeezed light};
\node[ds, align=center] at (7.1,0.45) {Fabry--P\'erot cavity};
\node[ds, align=center, rotate=90] at (4.75,2.8) {Fabry--P\'erot cavity};
\draw[->, ds, thick] (4.25,-2.3) -- (5.7,-2.3);
\node[ds, draw, align=center, anchor=west, inner sep=3pt] at (5.7,-2.3)
  {feedback control,\\calibration $\to s(t)$};
\node[ns, anchor=west] at (9.55,-0.85) {thermal};
\draw[ns, ->] (9.6,-0.8) -- (9.2,-0.3);
\node[ns, anchor=west] at (9.45,0.9) {seismic};
\node[ns, anchor=west] at (9.35,-0.15) {\shortstack[l]{radiation\\pressure}};
\node[ns, anchor=east] at (3.65,-2.3) {shot noise};
\draw[gr, decorate, decoration={snake, amplitude=1.2pt, segment length=6pt}, ->]
  (8.6,4.6) -- (6.0,2.0);
\node[gr, anchor=south west] at (7.3,4.0) {wave};
\fill[green!45!black!20] (5.6,-3.35) rectangle (10.4,-3.05);
\node[gr, anchor=north] at (8.0,-3.35) {local density fluctuations (Newtonian)};
\draw[gr, ->] (9.3,-3.05) -- (9.12,-0.35);
\draw[gr, thick] (0.0,3.6) -- (1.2,3.6); \draw[gr, thick] (0.0,3.6) -- (0.0,4.8);
\node[gr, align=center] at (0.9,4.25) {second\\site};
\draw[gr, dashed, <->] (1.3,3.9) -- (3.4,3.2);
\node[gr, align=center, anchor=north] at (2.2,3.4) {coincidence};
\end{tikzpicture}%
}
\caption{Simplified layout of a LIGO detector, after \citet{LIGO2016}. In blue, the
elements on the side of the data that convert the light into the calibrated strain
$s(t)$; in orange, the main sources of noise; in green, the
gravitational fields at the detector besides the wave, and the coincidence between the two
sites.}
\label{fig:ligo}
\end{figure}
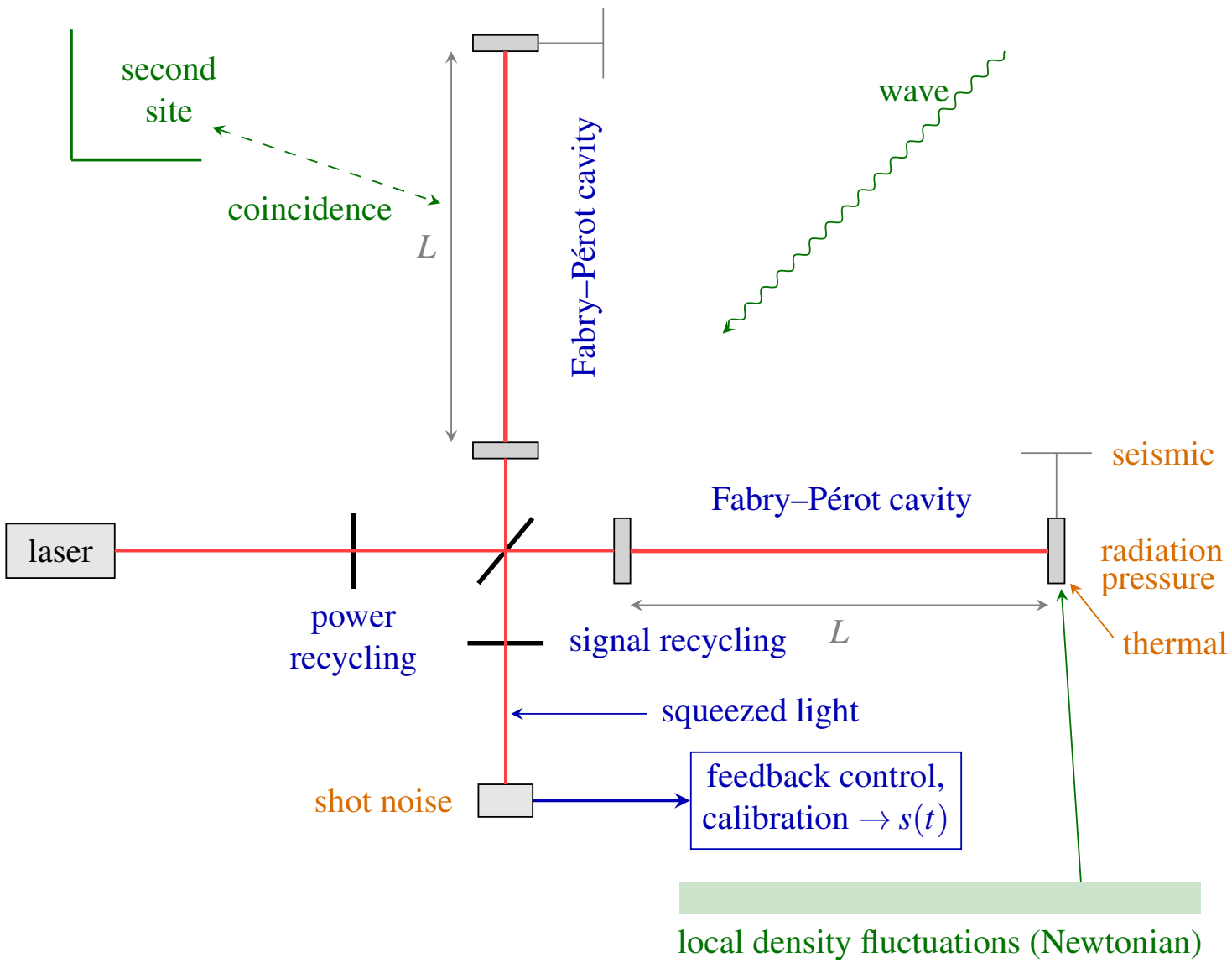

Each LIGO detector is, in its basic configuration, a Michelson interferometer with arms
of $L=4$~km, in which the schematised observer of \S\ref{sec:michelson} is realised as
before. The mirrors are suspended as pendulums, so that above a few hertz they behave
as free test masses along the beam, and a passing gravitational wave changes the two arm
lengths differentially, by $\Delta L/L\sim10^{-21}$ for the signals detected so far
\citep{Maggiore:2007ulw,LIGO2016}. LIGO differs from the Michelson interferometer in
two respects (Fig.~\ref{fig:ligo}).

\begin{itemize}
    \item \emph{Construction.} The interferometer adds Fabry--P\'erot cavities in the
arms, power and signal recycling, multi-stage seismic isolation, feedback control, and
squeezed light \citep{LIGOScientific:2014pky,tse2019quantum}. Calibration converts the raw
output into a time series $s(t)$, the differential change in arm length divided by $L$,
whatever its cause, whose validity is checked through the familiar strategies of the
epistemology of experiment, such as the injection of known signals \citep{Elder2020}. This
complicates the Michelson case without adding a new ingredient for present purposes.

    \item \emph{Environment.} Ground motion, thermal fluctuations of the suspensions and
mirror coatings, and the quantum nature of light change the output more than a wave does:
the signal is \emph{buried} in noise.\footnote{A few loud events, such as GW150914, become
visible by eye once the data are whitened and band-passed \citep{LIGO2016}, but most emerge
only after matched filtering against waveform templates. I take the signal to be buried,
as in the typical case.} Furthermore, at LIGO's sensitivity the arm length is also
changed within the band by local gravitational effects: fluctuations of the local Newtonian
field caused by seismic and atmospheric density changes, which displace the mirrors
directly. The idealised interferometer assumed that the wave was the only field at the
detector; for a real detector this assumption fails.
\end{itemize}

\subsection{Experimental methodology: the signal--environment split}
\label{sec:split}

The calibrated series is split as
\begin{equation}
  s(t) = h(t) + n(t),
  \label{eq:split-data}
\end{equation}
where $h$ is a slot for the response \eqref{eq:response}, the length variation that a
gravitational wave would produce, and $n(t)$ is everything else. Unlike in
\S\ref{sec:michelson}, $h$ cannot be read off the data: the data alone give no
informative estimate of the length variation produced by the wave. Filling the slot
requires three steps: a separation of the wave by frequency, an assignment of the in-band
gravitational effects of the environment, and a statistical model of what remains.

The slot is meant for a gravitational wave, but the wave is not the only gravitational
effect at the detector. In a finite region with sources outside it there is no exact
separation of the field into wave and background: within the region, waves cannot be
distinguished from time-varying near-zone fields \citep[\S2.3]{Flanagan:2005yc}. They can
be separated only approximately, when they vary much faster than the rest of the field
\citep[][\S1.4]{PhysRev.166.1263,Maggiore:2007ulw}. The weak-field metric
\eqref{eq:split} then contains the wave together with a background,
$h_{ab} = h^{\mathrm{B}}_{ab} + h^{\mathrm{W}}_{ab}$, separated by frequency, when the
frequency $f$ of the wave is much larger than the frequency $f_B$ on which the background
varies. This yields the \emph{local vacuum definition}: in a region in which nothing but
the wave varies above the separating scale, a gravitational wave is the part of the field
above that scale, in its transverse-traceless form, in a frame of the region, with
curvature
\begin{equation}\label{eq:riemann}
  R^{\mathrm{W}}_{0i0j} = -\tfrac12\,\ddot h^{\mathrm{W}}_{ij}
  \Bigl[1+O\bigl(\tfrac{f_B}{f}\bigr)\Bigr].
\end{equation}
For a wave from a distant source, $h^{\mathrm{W}}_{ij}$ is the far-zone field $h_{ij}$ of
\S\ref{sec:farzone} at the detector, and the slot $h$ is its response
\eqref{eq:response}. At LIGO the frame is that of the detector, and the separating scale
is the lower edge of its band, of about ten hertz.

At the detector, however, the wave is not the only thing that varies above the separating
scale. The separation by frequency removes the slowly varying background, but not the
gravitational effects that vary within the band. On the side of the data, the
gravitational contribution to the arm length therefore decomposes as
\begin{equation}\label{eq:gravsplit}
  \Bigl(\frac{\Delta L}{L}\Bigr)_{\mathrm{grav}}
  = \Bigl(\frac{\Delta L}{L}\Bigr)_{\mathrm{out}}
  + \Bigl(\frac{\Delta L}{L}\Bigr)_{\mathrm{in}},
  \qquad
  \Bigl(\frac{\Delta L}{L}\Bigr)_{\mathrm{in}}
  = D^{ij}h^{\mathrm{W}}_{ij} + \Bigl(\frac{\Delta L}{L}\Bigr)_{\mathrm{grav-env}} .
\end{equation}
The out-of-band part, produced by the background $h^{\mathrm{B}}_{ab}$, tides and other
slow changes of the local field, is removed by restricting $s(t)$ to the band. The
in-band part contains, besides the wave, the contribution of the environment:
fluctuations of the local Newtonian field caused by seismic and atmospheric density
changes, which displace the mirrors directly. Their contribution to $\Delta L/L$ cannot be
distinguished by the detector from that of a wave. It is therefore assigned to $n$ by
stipulation. The stipulation is supported by environmental monitoring, which estimates
the local Newtonian noise, and by coincidence, since local effects at the two sites are
uncorrelated while a wave must appear in both.

Besides the wave and $(\Delta L/L)_{\mathrm{grav-env}}$, other variations of $s(t)$ are
present: changes in arm length produced by forces on the mirrors, such as ground motion
transmitted through the suspensions, thermal fluctuations and radiation pressure
(\S\ref{sec:ligo}), and shot noise, which is no change in arm length at all but a
fluctuation of the output that calibration converts into $s(t)$ like any other. Together
with $(\Delta L/L)_{\mathrm{grav-env}}$, they form $n$. None of them can be followed
individually in the data, and $n$ can be characterised only statistically. It is taken to
be stationary and Gaussian, and therefore fully characterised by its spectral density
$S_n(f)$,
$\langle \tilde{n}^*(f)\,\tilde{n}(f')\rangle = \tfrac{1}{2}\,\delta(f-f')\,S_n(f)$
\citep[ch.~7]{Maggiore:2007ulw}, estimated from stretches of data around the time of
interest and checked against the noise budget of the detector. With it one defines the
noise-weighted inner product
\begin{equation}
(A|B) = 4\,\mathrm{Re}\int_0^\infty df\,\frac{\tilde{A}^*(f)\,\tilde{B}(f)}{S_n(f)},
\label{eq:inner}
\end{equation}
in which the probability of a noise realisation is
$p(n) \propto \exp[-\tfrac{1}{2}(n|n)]$. The space of possible outputs thereby acquires a
geometry fixed by the noise of the instrument, with distances measured in units of noise
standard deviations.

The three steps differ in kind. The separation by frequency is stated in General
Relativity, and holds up to corrections in $f_B/f$ \eqref{eq:riemann}: like the
conditions of \S\ref{sec:michelson}, it acquires truth conditions only relative to a
tolerance. The assignment of $(\Delta L/L)_{\mathrm{grav-env}}$ to $n$ is stated neither
in the theory nor read off the data: it is a stipulation, supported by environmental
monitoring and by coincidence. The noise model fixes only the statistics of $n$, with a
form estimated from the data and revised on each occasion. Together, the three steps
constitute the \emph{signal--environment split}, which I write $E$. It contains a formal
step, but as a whole it is an element of experimental methodology.

\subsection{Identification and evidence}
\label{sec:evidence}\label{sec:matched}

The template $h(t;\theta)$ is the response \eqref{eq:response} to the theory model
\eqref{eq:modes} at the distance $D$ of the detector, where $\theta$ collects the
parameters of the source: besides the intrinsic parameters $\theta_{\mathrm{int}}$, its
distance and orientation. Since $h$ cannot be read off the data, the identification is no
longer an equality of functions of time. It is made within the noise geometry, by
\emph{matched filtering}: the data are projected onto each template,
\begin{equation}
\rho = \frac{(s|h)}{\sqrt{(h|h)}},
\label{eq:snr}
\end{equation}
the optimal signal-to-noise ratio for a known waveform in Gaussian noise
\citep[ch.~7]{Maggiore:2007ulw}. A candidate is a template whose $\rho$ crosses a
threshold in both detectors within the light-travel time between them, and its
significance is estimated by shifting the data of one detector with respect to the other
many times and counting how often noise alone produces coincidences as loud. For GW150914
the combined signal-to-noise ratio was about 24, and the false-alarm rate below one per
203,000 years \citep{LIGO2016}. It is this identification, between the template and the
slot $h$ of the structured data model, that constitutes evidence for the detection of a
gravitational wave from a given source.

\subsection{The schematised observer revisited}
\label{sec:observer}

The two cases can now be compared. In both, the theory model $T_m$ is the
gravitational wave of \S\ref{sec:theorymodel}, represented at the detector by
$h_{+,\times}(u,D,\hat n;\theta)$, and the formal schematised observer
$S_{\mathrm f}$, freely falling masses obeying geodesic deviation, composes with
it to give the response \eqref{eq:response}. Both share the conditions
$d/D,\lambda/D\ll1$ and $L\ll\lambda$, which acquire truth values only relative
to the tolerance of the apparatus. This is the formal empirical meaning of a gravitational wave.

The cases diverge at the identification. In the idealised interferometer the
structured data model is the response itself, the identification is the
equality \eqref{eq:simpleid}, and the only element of methodology it requires
is the tolerance. At LIGO the data model is $s=h+n$, and the response occupies
only the slot $h$. Filling it requires the signal--environment split $E$ of
\S\ref{sec:split}: the separation by frequency, the assignment of the in-band
gravitational effects of the environment to $n$, and the characterisation of
$n$ through $S_n$, which fixes the geometry \eqref{eq:inner} in which the
identification is made. The observer that LIGO realises is therefore the pair
$S=(S_{\mathrm f},E)$. Table~\ref{tab:ligo} summarises the comparison.

\begin{table}[h]
\centering
\small
\renewcommand{\arraystretch}{1.3}
\begin{tabularx}{\linewidth}{|>{\raggedright\arraybackslash}p{2.4cm}
                               !{\vrule width 1.2pt}>{\raggedright\arraybackslash}X
                               |>{\raggedright\arraybackslash}X
                               !{\vrule width 1.2pt}>{\raggedright\arraybackslash}p{2.7cm}|}
\hline
 & Idealised interferometer & LIGO & Supplied by \\
\noalign{\hrule height 1.2pt}
Theory model $T_m$
  & $h_{+,\times}(u,r,\hat n;\theta)$
  & $h_{+,\times}(u,r,\hat n;\theta)$
  & General Relativity  \\
\hline
Schematised observer $S_{\mathrm f}$
  & free masses, geodesic deviation
  & free masses, geodesic deviation
  & General Relativity \\
\hline
Schematised theory model $T_m\otimes S_{\mathrm f}$
  & $\Delta L/L = D^{ij}h_{ij}(t)=F_+\,h_+ + F_\times\,h_\times$
  & $\Delta L/L = D^{ij}h_{ij}(t)=F_+\,h_+ + F_\times\,h_\times$
  & General Relativity \\
\hline
Domain of validity
  &  $d/D,\lambda/D\ll1$; $L\ll\lambda$
  &  $d/D,\lambda/D\ll1$; $L\ll\lambda$; $f\gg f_B$
  & General Relativity (in terms of tolerance) \\
\hline
Raw data
  & output power $P(t)$
  & error and control signals
  & Experimental practice \\
\hline
Experimental methodology
  & Tolerance $\epsilon$
  & Tolerance $\epsilon$; signal--environment split $E$
  & Experimental practice and General Relativity \\
\hline
Structured data model
  & $s(t) = \Delta L/L$
  & $s(t) = h(t) + n(t)$, $h$ the slot for the response \eqref{eq:response}
  & Experimental practice \\
\hline
Identification
  & equality, $s(t) = D^{ij}h_{ij}(t)$
  & matched filtering, $\rho$ above threshold in coincidence
  & \\
\hline
\end{tabularx}
\caption{What the identification requires, for the idealised interferometer and for LIGO,
to yield evidence for the claim \emph{a gravitational wave has been detected}.}
\label{tab:ligo}
\end{table}
That methodology enters the evidence for a detection is not in dispute. The
question is whether it also enters what the detection claim means: whether, at
LIGO, the formal meaning of ``gravitational wave'' reaches the apparatus through
$T_m\otimes S_{\mathrm f}$ alone, with the tolerance and the split serving only
to establish that the data agree with it, or whether it reaches the apparatus
only together with them. In the next section I argue for the second: the formal
meaning of ``gravitational wave'' reaches the apparatus only through what I call
material empirical meaning, which includes methodology, and with it the division of
labour of the standard view is given up.
\section{Material empirical meaning}
\label{sec:semanticsview}

I first state the standard view of empirical meaning for the idealised
interferometer, together with the challenge that the tolerance poses to it
(\S\ref{sec:semview}). I then show what the signal--environment split does to
it at LIGO (\S\ref{sec:fields}), present the alternative that I defend,
material empirical meaning (\S\ref{sec:material}), and ask which elements of
methodology belong to it (\S\ref{sec:neutralisation}).

\subsection{The standard view and the tolerance}
\label{sec:semview}\label{sec:conditions}

On the semantic view a theory is a class of models, and it is empirically
adequate ``if it has some model such that all appearances are isomorphic to
empirical substructures of that model'' \citep[p.~64]{vanFraassen1980}, the
appearances being data models built by the methods of the experiment
\citep{Suppes1962}. What I have called the standard view combines it with a
division of labour, in which the theory together with a formal schematised
observer fixes what a claim says about the data, while methodology is confined
to the construction of the data model and to the assessment of evidence.
Combined in this way, the semantic view yields an account of empirical meaning.
I write it as a conditional on data models,
\begin{equation}\label{eq:conditional}
  C \;\rightarrow\; \bigl(\, Q \;\rightarrow\; R \,\bigr),
\end{equation}
where $Q = T_m\otimes S_{\mathrm f}$ is the claim, $R$ a condition on the data
model $s(t)$, and $C$ the conditions under which the conditional applies at
all.\footnote{The claim is the composition $T_m\otimes S_{\mathrm f}$, which
differs from the conjunction $T_m\wedge S_{\mathrm f}$: the schematised observer
is what gives the theory model its empirical content, and its role exceeds that
of an auxiliary hypothesis.} For the idealised
interferometer, $Q$ is the length variation $D^{ij}h_{ij}$ that the observer
selects from the wave (\S\ref{sec:michelson}), and $R$ is the equality
\eqref{eq:simpleid}, $s(t) = D^{ij}h_{ij}(t)$. When the identification
succeeds, the data model is isomorphic to the empirical substructure that the
schematised observer picks out. This is what I call \emph{formal empirical
meaning}: the claim says, in the terms of the theory, what an observer of that
kind would register.

The problem lies in $C$, which contains the conditions of the schematised
theory model (Table~\ref{tab:ligo} and \S\ref{sec:farzone}). They are of two
kinds: those of the formal schematised observer, and those under which the
concept of a gravitational wave applies at all. The second kind arises because
a concept may have a domain narrower than that of the theory in which it is
defined, and the claim to be made concerns a gravitational wave, a specific
part of the gravitational field at the detector.

As shown in \S\ref{sec:michelson}, both kinds of conditions acquire truth values
only relative to a tolerance $\epsilon$, which the apparatus supplies. This is the
point of
\citeauthor{curiel2020schematizingobserverepistemiccontent}'s \citeyearpar{curiel2020schematizingobserverepistemiccontent} criticism of the
semantic view. In his terms, a theory has
a \emph{regime of propriety}, the family of systems within which its quantities
are well defined and its constraints satisfied, whose bounds ``can never be
determined by analysis of the formalism and theoretical machinery of the theory
alone'', since the constraints need only hold to the accuracy required by the
experimental techniques used to probe them. The regime of propriety, Curiel
concludes, ``must be included as part of the theory's semantics''. In
\eqref{eq:conditional}, this is the role of $C$: where $C$ fails, the
conditional does not apply, and $Q$ is neither confirmed nor refuted by the
data; and whether $C$ holds is settled by the tolerance of an apparatus.

A defender of the standard view can grant this and \emph{conditionalise}. I
write $C_\epsilon$ for the claim that the corrections lie below $\epsilon$; the
empirical meaning is then the family of conditionals
$C_\epsilon \rightarrow (Q \rightarrow R)$, one for each $\epsilon$, each stated
in the terms of the theory and each restricting the data model, since $R$ must
hold within $\epsilon$. Which member applies to a given apparatus is settled by
experiment. The defender can thus accept that the regime must be found by
experiment, and still hold that, once found, the contribution of the apparatus
drops out: what remains is formal empirical meaning, indexed by a tolerance. I
return to whether this suffices in \S\ref{sec:neutralisation}. For the idealised
interferometer, at least, the standard view survives in conditionalised form.

\subsection{The signal--environment split}
\label{sec:fields}\label{sec:noise}

At LIGO the identification requires, besides the tolerance, the
signal--environment split $E$ (\S\ref{sec:split}). The split has three
consequences for the standard view.

\paragraph{(a) The environment cannot be conditionalised}
Three quantities are in play: $\psi_4^0$ at null infinity, which carries the
concept (\S\ref{sec:asymptotic}); $h^{\mathrm{tt}}_{ij}$ at the distance $D$ of
the detector (\S\ref{sec:farzone}); and what the apparatus that realises
$S_{\mathrm f}$ registers, the in-band gravitational contribution to the arm
length, whatever produces it, $(\Delta L/L)_{\mathrm{in}}$ \eqref{eq:gravsplit}.
A claim that a gravitational wave has been detected requires two links between
them:
\begin{equation}\label{eq:chain}
  \psi_4^0 \;\overset{\mathrm{(A)}}{\longleftrightarrow}\;
  h^{\mathrm{tt}}_{ij}(D) \;\overset{\mathrm{(B)}}{\longleftrightarrow}\;
  (\Delta L/L)_{\mathrm{in}} .
\end{equation}
Link (A) is fixed by the theory: within the theory model, the far-zone field is
identified with $\psi_4^0$ up to corrections bounded by $d/D$ and $\lambda/D$,
ratios of parameters of that model. In the idealised interferometer link (B) is
trivial, since the wave is assumed to be the only field at the detector:
$(\Delta L/L)_{\mathrm{in}} = D^{ij}h^{\mathrm{tt}}_{ij}$.

At LIGO link (B) is of a different kind. The theory model is a spacetime in
which the binary is alone: the asymptotic definition, and with it the far-zone
field from which the template is computed, presuppose an isolated source. The
detector stands in a spacetime that contains other sources, starting with the
Earth, in whose near zone it sits. There $\psi_4^0$ is not defined for the
binary alone. In the weak field General Relativity licenses a decomposition
\begin{equation}\label{eq:linkB}
  (\Delta L/L)_{\mathrm{in}} = D^{ij}h^{\mathrm{tt}}_{ij}
  + (\Delta L/L)_{\mathrm{grav-env}},
\end{equation}
in which the first term has the form of the template whatever the environment
is. But this is a decomposition by source, and the theory offers it only as a
conditional: if the field is so split, the binary's term has the form of the
template. The split itself is not supplied. The theory model contains no
environment, and the theory states no bound on
$(\Delta L/L)_{\mathrm{grav-env}}$. Given an environment $X$, it describes its
contribution; but conditionalising over $X$, as over the tolerance, restricts
nothing, since $(\Delta L/L)_{X}$ is arbitrary within the band in size and in
form, and may mimic the template or cancel it.\footnote{The local Newtonian
fluctuations at LIGO vary over tens to hundreds of metres, much less than the
arm length; the curvature between the mirrors is then far from uniform, and
geodesic deviation, on which $S_{\mathrm f}$ rests, does not describe their
effect.} Nor can a bound be placed in $C$: what the assignment at LIGO requires
is that the environmental contribution be noise-like, stationary and
uncorrelated between the sites, whatever its size relative to the signal, and
this is a characterisation that General Relativity does not state.

\paragraph{(b) Without $E$ there is no data model}
At LIGO the data alone give no informative estimate of the contribution of the
wave: any such estimate is obtained within the characterisation of $n$ that $E$
provides, which fixes the geometry \eqref{eq:inner} in which $h$ is separated
from $n$.\footnote{Even the reconstructions of the waveform of GW150914 that use
no templates \citep{LIGO2016} are obtained by whitening with $S_n$ and by
requiring coherence between the sites.} No data model built without $E$ has
$D^{ij}h_{ij}$ as its content. Nor can the characterisation of $n$ be counted
among the statistics of the data in Suppes's sense. Suppes restricts models of
the data to ``those aspects of the experiment which have a parametric analogue
in the theory'' \citep[p.~258]{Suppes1962}; in his own example the theory is
itself probabilistic, so that the statistical structure of the data has its
analogue in the theory. General Relativity has no such analogue for $n$. The
structure to which LIGO's data are fitted, a template together with a
stationary Gaussian process, is therefore not a model of General Relativity;
and part of what the process contains, the in-band gravitational environment,
is content that the theory could describe and that $E$ assigns to the noise.
The mapping between data models and the models of General Relativity thus
never runs from the output of the apparatus: it holds only once $E$ has been
built in somewhere.

\paragraph{(c) The empiricist's option}
One place to build it in is the construction of the data.
\citet[pp.~251--252]{vanFraassen2008} allows the data to be ``policed'' for
noise and smoothed into a \emph{surface model}, a step that involves an
empirical hypothesis of its own. Placed there, $E$ yields a surface model of the
cleaned variation of the arms, and this is embeddable in a model of General
Relativity: the isolated binary, composed with $S_{\mathrm f}$. Empirical
adequacy requires no more than that some model fit, and both the semantic view
and the division of labour of the standard view are preserved. This option is
coherent, and it is the one an empiricist will take. Its cost is in what the
claim then means. The meaning that reaches the data is formal empirical
meaning, that of a spacetime in which the binary is alone and the detector is
noiseless; what the evidence supports is that General Relativity is
empirically adequate to a variation of the arms of the form of the template.
That a wave emitted by a binary of given masses and distance was registered at
LIGO remains a claim construed literally, and the formal meaning of
``gravitational wave'' does not reach the apparatus.\footnote{A causal theory
of reference does not avoid the split. It fixes the referent of ``gravitational
wave'' as the cause of the template-shaped variation; but in-band environments
allowed by General Relativity can cause the same variation, so that singling
out the radiation of the binary as the cause requires $E$. Without it, the
causal story reaches at most an in-band gravitational disturbance of
unspecified origin.}

\subsection{Material empirical meaning}
\label{sec:material}

The other place to build $E$ in is the claim. The observer that LIGO realises is
the pair $S=(S_{\mathrm f},E)$ (\S\ref{sec:observer}), and the claim formed with
it is
\begin{equation}\label{eq:QE}
  Q = T_m\otimes S = T_m \otimes_E S_{\mathrm f} , \qquad
  C_\epsilon \;\rightarrow\; \bigl(\, Q \;\rightarrow\; R \,\bigr).
\end{equation}
Composed with the full schematised observer, the theory model yields
\begin{equation}\label{eq:fullmodel}
  \frac{\Delta L}{L} = h(\theta) + n ,
\end{equation}
where $h(\theta)$ is the template of the binary and $n$ the process that $E$
characterises, with the in-band environment assigned to it. The schematised
theory model is thus a family of stochastic processes indexed by the parameters
of the source, and the data model $s = h + n$ is a realisation of a process of
this kind. $R$ states that $s - h(\theta)$ is a realisation of the process
described by $E$. For the first time at LIGO, the schematised theory model and
the data model are structures of the same kind.

The identification is still no equality of functions of time: it is a
statistical fit, made by matched filtering against a threshold and assessed by
coincidence (\S\ref{sec:evidence}).
In this sense the semantic view is preserved, as it was on the empiricist's
option, and consequence (b) of \S\ref{sec:fields} is met: the data are fitted to
a class of models, as the semantic view requires. The class, however, is
$T_m\otimes_E S_{\mathrm f}$, which the theory constructs only together with the
split, and which contains a structure, the process $n$, with no analogue among
the models of General Relativity. What is given up is the division of labour of
the standard view, on which the class to which the data are fitted would be
fixed by the theory and its formal schematised observer alone, with methodology
placed entirely on the side of the data.

The two places in which $E$ can be built in thus differ in what the
identification carries, and this answers consequence (a). With
$E$ in $Q$, the $h$ of the data model can be read as the wave of the binary:
link (B) is supplied by $E$, link (A) by the theory, and through both the formal
meaning of $\psi_4^0$ reaches the evidence. The formal meaning of
``gravitational wave'' survives at LIGO, and it survives because $E$ enters what
the term means there. Of the components of $E$, the assignment of the in-band
gravitational environment is the more basic: it would be needed even for a
detector without instrumental noise, since without it the claim says nothing
about what the detector registers.

The conditions $C$ also change status. In \S\ref{sec:semview} they
were conditionalised: a family of conditionals, one for each tolerance, that no
apparatus instantiates. Here they are satisfied: LIGO is an observer whose
tolerance lies in the set that the conditionals admit, with wide margins. The
exact value of the tolerance does not matter, only that some actual observer has
one in that set (\S\ref{sec:neutralisation}).

The three layers of meaning can now be stated. The theory has \emph{formal
meaning}: $\psi_4^0$ and the far-zone field are defined and inferentially
related (\S\ref{sec:standard}). With $S_{\mathrm f}$ the claim has \emph{formal
empirical meaning}: what an idealised interferometer, noiseless and alone, would
register (\S\ref{sec:semview}). With the full schematised observer it has
\emph{material empirical meaning}: the formal meaning together with the elements
of methodology that are required to carry it into an actual apparatus. Material
empirical meaning is logically prior to evidence. It fixes what the term
describes in the apparatus, here that the $h$ of the data model is the wave of
the binary; whether the data show it to be there is settled by the
identification. The formal theory, even with a formal schematised observer,
therefore does not saturate the empirical meaning of the detection
claim.\footnote{\citet{curiel2020schematizingobserverepistemiccontent} holds the
stronger view that there is no empirical meaning without experimental practice.
I share it, but argue here for the weaker thesis of non-saturation, which
can be established on premises that the defender of the standard view accepts.}

\subsection{Neutralisation and grounding}
\label{sec:neutralisation}

Having introduced methodology as part of the empirical meaning of theoretical
terms, a natural question arises: whether every element of methodology that an
identification requires belongs to what the term means at the apparatus. The
idealised interferometer already shows that some do not (\S\ref{sec:michelson}).
There optics and calibration are needed to construct $s(t)$, yet neither appears
in the identification \eqref{eq:simpleid}, which relates the structured data
model to the schematised theory model whatever operations secured the relation
between the output and the length variation. Whichever correct optics and
calibration were used, the conditional on which the claim rests, and with it the
verdict on the data, is the same. I say that an element of methodology is
\emph{neutralised} when the identification, and the verdict it yields, is the
same whichever admissible way the element is carried out. Material empirical
meaning is thereby refined: what the term says of the apparatus comprises,
besides the formal meaning, the elements of methodology that are not
neutralised, while the neutralised ones remain required for the identification
to be made. In the idealised interferometer neutralisation takes its simplest
form, \emph{absence}: optics and calibration do not occur in the conditional at
all. The same holds at LIGO for the theories of the apparatus, the optics, the
calibration and the control systems: only the structured data model enters the
conditional, and any correct calibration yields the same $s(t)$.

The two elements of methodology that the analysis of
\S\S\ref{sec:semview}--\ref{sec:fields} brought out, the tolerance and the
signal--environment split, cannot be neutralised in this way, since both appear
in the conditional \eqref{eq:QE}, the first in $C_\epsilon$ and the second in
$Q$. The tolerance is nonetheless neutralised, in a second way, by
\emph{invariance}: every alternative from a class of admissible alternatives
yields the same verdict on the data, so that the claim is identified or not,
with the same values of its parameters within resolution. Invariance is
non-trivial only when the class of admissible alternatives is specified by a
bound that the theory itself states, since otherwise admissibility could be
defined so that invariance holds by construction. For the tolerance this
condition is met. The theory bounds the corrections in powers of its ratios; an
observer is admissible if this bound, evaluated in its domain, lies below its
tolerance; and every admissible observer yields the same verdict. At LIGO this
holds with wide margins: for GW150914, $\lambda/D$ is of order
$10^{-20}$--$10^{-19}$, while the resolution is of order $10^{-2}$
\citep{LIGO2016}.\footnote{Invariance of this kind is familiar from the use of maps:
one must judge ``I am now here on the map'', a judgement that can be made in
indefinitely many ways while the map stays the same \citep[pp.~78--80]{vanFraassen2008}.
The analogy holds only in part, since the map supplies the admissible locations, whereas
the theory supplies only a criterion of admissibility.}

The signal--environment split fails the condition. The theory states no bound on
the environment, and so specifies no class of admissible environments over which
the verdict would be the same (\S\ref{sec:fields}); the characterisation of $n$
is fixed by practice and revised by the data on each occasion. Its formal step,
the separation by frequency, is bounded in $f_B/f$ and neutralised by invariance
like the other conditions; what remains, the assignment of the in-band
environment and the noise model, is not. $E$ is therefore not neutralised, and it belongs to the material empirical meaning of
``gravitational wave'' at LIGO.

Neutralisation by invariance does not make the observers drop out. The theory
supplies only the criterion of admissibility, intensionally, as a bound in powers of its ratios, and leaves open
which observers satisfy it, since their domains, methodologies and tolerances
are not quantities of the theory. The set over which the verdict is invariant is
therefore given extensionally, by the schematised observers that actually secure
$C_\epsilon$ in a research programme, each with its own methodology, including
the elements of it that are not neutralised; no observer of any programme is at
null infinity. I say that material empirical meaning is \emph{grounded} on this
set. The tolerance is neutralised, but grounded: the claim does not depend on
which admissible observer secures $C_\epsilon$, but it depends on there being
one, and that the criterion is met is not a fact of the theory. The condition is
not idle, since a structure may be defined with full rigour and have no observer
that secures its conditions, such as the conformal completion of spacetime
(\S\ref{sec:definitions}). This is what separates material empirical meaning from
the conditionalised formal empirical meaning of \S\ref{sec:semview}, a family of
conditionals that no observer needs to instantiate.

The result is that the material empirical meaning of ``gravitational wave'' at
LIGO contains $E$, and is grounded on the observers that secure its conditions.
$E$ belongs to the empirical meaning of the term as it is realised at LIGO; its
particular values, a given $S_n$ on a given day, belong to the content of a
particular detection claim. I can now say when a claim is \emph{materially
supported}: when an observer secures its conditions $C_\epsilon$, fixes the
split $E$, and the identification succeeds. Material support of an idealisation
(\S\ref{sec:definitions}) is the special case in which the claim is related to
the data through demotion.

\section{Idealisation and the definition of a gravitational wave}
\label{sec:idealisations}\label{sec:idealrole}

Read literally, the definition of a gravitational wave of \S\ref{sec:standard} describes
no situation in which a detector could stand: it places the wave at null infinity, and it
requires the source to be alone in an otherwise empty, asymptotically flat spacetime. The
claim that LIGO made nonetheless requires it. The asymptotic definition fixes what a
gravitational wave is, $\psi_4^0$, free of the Coulombic part of the field and of the tetrad dependence it has at a finite distance; the isolated source fixes what it is a wave of, since the masses, spins
and distance that the template carries are parameters of a spacetime in which the binary is
alone. The detection claim thus identifies something at the detector as an instance of what
a fictitious spacetime defines. I take as my starting point the standard account of
idealisation. \citet{Norton:2012} characterises an idealisation as ``a real or
fictitious system, distinct from the target system, some of whose properties provide an
inexact description of some aspects of the target system''. The isolated, asymptotically
flat spacetime satisfies this characterisation, but the detection claim runs in the other
direction: in Norton's account the idealisation describes the target, while in the claim
the target is identified through the idealisation. I reconstruct Norton's distinction
between approximation and idealisation with the tools of \S\S\ref{sec:detection}--\ref{sec:semanticsview}, so as to make sense of this
direction (\S\ref{sec:reconstruction}), and use it to state when a quantity defined by an
idealisation is supported by the data (\S\ref{sec:definitions}).

\subsection{Idealisations as bearers of definitions}
\label{sec:reconstruction}\label{sec:norton}

The conditions of an empirical claim are of two kinds. Conditions of a \emph{family} state
which factors are present in the situation represented: a medium through which a body
falls, other sources and fields, an observer at a finite distance from the source. I call
a family the class of theory models that satisfy a set of such conditions. Conditions of
the \emph{claim}, $C_\epsilon$, state that the corrections these factors produce lie below
the tolerance $\epsilon$ of an observer (\S\S\ref{sec:michelson}, \ref{sec:semview}). The
first are stated in the theory; the second acquire truth values only relative to an
observer.

I call an \emph{idealisation} a model in which a condition of the family is removed: a
body falling in a vacuum, or a spacetime in which the binary is alone and which is
asymptotically flat. Removing a condition changes more than the value of a parameter. The
corrections that the removed factor produces vanish identically, so that, with respect to
that condition, $C_\epsilon$ holds for every $\epsilon$, $\epsilon=0$ included, and the
idealisation is exact. With the condition, the idealisation also removes the methodology
that a claim under that condition would need: the tolerance, where the theory bounds the
corrections that the condition brings, and a split of the kind described in
\S\ref{sec:split}, where it does not. The chain \eqref{eq:chain} shows both cases. The
far-zone field $h^{\mathrm{tt}}_{ij}$ removes the other sources, and with them the split
and the tolerance on $f_B/f$, since there is neither an environment to assign nor a
background to separate; it keeps the finite distance, and with it the tolerance on $d/D$
and $\lambda/D$. $\psi_4^0$ removes the finite distance as well, and with it the last
tolerance on which the definition depended, together with the dependence on the tetrad.
Because idealisations eliminate methodology, their content with respect to the removed
condition is the same for every observer, and this is what allows them to define.

Norton's notion of inexactness can be reconstructed in the same terms, as two notions. A
description is \emph{exact} relative to a model when the corrections that separate them
vanish identically, and \emph{inexact within $\epsilon$} for an observer when they are
non-zero but lie below $\epsilon$. The first notion is formal, given by the theory; the
second is relative to an observer, and presupposes the first, since only the theory says
what the corrections are. Norton's examples concern the formal notion: in his body falling
through a weakly resisting medium, $v=gt$ is inexact relative to the model $\dot v=g-kv$
\citep[\S2.2]{Norton:2012}. The observer-relative notion, which an empirical claim
requires, is what he leaves to ``some standard of admissible inexactness for each target
system, even if vague'' \citep[p.~209]{Norton:2012}, and the tolerance of a schematised
observer gives it content. The reconstruction also says what distinguishes an idealisation from
a system that merely resembles its target, such as a model organism \citep{Gelfert2016}. A
rat used in place of a human removes no condition of the target: it belongs to a family of
its own, eliminates no methodology, and no theory supplies a step from it to its target.

\subsection{Demotion and material support}
\label{sec:definitions}

An idealisation acquires material empirical meaning only when it is \emph{demoted}, that
is, identified with an approximation of the target. For Norton, an idealisation is demoted
by discarding the idealising system and keeping the description
\citep[\S2.3]{Norton:2012}; this presupposes a relation between the framework of the
idealisation and that of the target, which in his example Newtonian mechanics supplies, as
$gt$ becomes the first term of an expansion in $k$. On my account, demotion reverses the
movement by which the idealisation was obtained, in two steps. In a \emph{formal step} the
theory restores the removed condition and states the corrections that separate the
idealisation from the members of the family. In an \emph{empirical step} the methodology is
restored, and the idealisation is identified with the members of the family that a
schematised observer cannot tell apart from it, given its tolerance and its split. This
class of models is the target of the claim.

What the empirical step requires depends on whether the theory bounds the corrections
restored in the formal one, and the two links of \eqref{eq:chain} fall on either side of
this line (Table~\ref{tab:demotion}). For $\psi_4^0$ with respect to the far-zone field, the
formal step is \eqref{eq:identity} read at $r=D$, with corrections bounded in $d/D$ and
$\lambda/D$; the empirical step restores the tolerance, and is neutralised by invariance
(\S\ref{sec:neutralisation}). This is link (A), and the demotion is by scale. For the
far-zone field with respect to the detector, the formal step is the decomposition
\eqref{eq:linkB}, which restores the other sources: a background bounded in $f_B/f$, and an
in-band environment on which the theory states no bound. The empirical step restores the
tolerance on $f_B/f$ and the split $E$, and inexactness acquires content only within the
noise geometry that $E$ provides. This is link (B), and the demotion is by the split, which
is not neutralised. One model can thus play both roles: the far-zone field is an
approximation with respect to the distance of the observer and an idealisation with respect
to the other sources.\footnote{\citet[ch.~12]{Frigg2023} distinguishes limit idealisations
from factor exclusions. The distinction does not line up with mine: the fall in a vacuum
excludes a factor and is demoted by scale, since the theory bounds the drag in powers of
$kt$. What decides the step is whether the theory bounds the corrections that the removed
condition brings.}

\begin{table}[h]
\centering
\small
\renewcommand{\arraystretch}{1.3}
\begin{tabularx}{\linewidth}{|>{\raggedright\arraybackslash}p{2.8cm}
                               !{\vrule width 1.2pt}>{\raggedright\arraybackslash}X
                               |>{\raggedright\arraybackslash}X|}
\hline
 & $\psi_4^0$ w.r.t.\ $h^{\mathrm{tt}}_{ij}$ & $h^{\mathrm{tt}}_{ij}$ w.r.t.\ the detector \\
\noalign{\hrule height 1.2pt}
Defines
  & what a gravitational wave is
  & what it is a wave of: the binary and its parameters \\
\hline
Condition removed
  & a finite distance from the source
  & other sources and fields present \\
\hline
Methodology eliminated
  & tolerance on $d/D$, $\lambda/D$
  & split $E$, with the tolerance on $f_B/f$ \\
\hline
Formal step of demotion
  & \eqref{eq:identity} at $r=D$
  & \eqref{eq:linkB} \\
\hline
Bound on the restored corrections
  & yes, in powers of $d/D$ and $\lambda/D$
  & for the background, in powers of $f_B/f$; none for the in-band environment \\
\hline
Empirical step of demotion
  & tolerance: inexact within $\epsilon$
  & tolerance on $f_B/f$, and split $E$: inexact within the noise geometry \\
\hline
Link of \eqref{eq:chain}
  & (A)
  & (B) \\
\hline
Neutralised (\S\ref{sec:neutralisation})
  & yes, by invariance
  & the frequency separation only; the assignment and the noise model, no \\
\hline
\end{tabularx}
\caption{The two steps of the idealisation of the theory model, and their demotion.}
\label{tab:demotion}
\end{table}

The layers of meaning of \S\ref{sec:material} can now be read off the observers that each
level of the chain admits (Table~\ref{tab:layers}). $\psi_4^0$ has a formal observer, the
null generators of $\mathscr{I}^+$, along which it is a function of the retarded time
$u$;\footnote{This observer requires the conformal completion of spacetime, in which
$\mathscr{I}^+$ is a boundary and $\psi_4^0$ the value of a component of the rescaled Weyl
tensor \citep{DAmbrosio:2022}. Without it, the plain limit $r\to\infty$ of the metric is
flat spacetime and only the rescaled limit $r\,\psi_4$ survives: in Norton's terms, a limit
property that is no property of the limit system \citep[p.~214]{Norton:2012}.} no tolerance
enters, since the corrections vanish identically there. Freely falling masses in the
spacetime of the isolated binary are a formal observer at a finite distance, with a
tolerance. LIGO is the pair $(S_{\mathrm f},E)$. Only the last is \emph{grounded}
(\S\ref{sec:neutralisation}); the first two are stated with full rigour, and no observer of
any research programme instantiates them.

\begin{table}[h]
\centering
\small
\renewcommand{\arraystretch}{1.3}
\begin{tabularx}{\linewidth}{|>{\raggedright\arraybackslash}p{3.2cm}
                               !{\vrule width 1.2pt}>{\raggedright\arraybackslash}X
                               |>{\raggedright\arraybackslash}p{1.6cm}
                               |>{\raggedright\arraybackslash}p{1.6cm}
                               |>{\raggedright\arraybackslash}X|}
\hline
 & Observer & Tolerance & Grounded & Layer of meaning \\
\noalign{\hrule height 1.2pt}
$\psi_4^0$
  & null generators of $\mathscr{I}^+$
  & none
  & no
  & formal empirical (exact) \\
\hline
Idealised interferometer
  & $S_{\mathrm f}$ in the spacetime of the isolated binary
  & yes
  & no
  & formal empirical \\
\hline
LIGO
  & $(S_{\mathrm f},E)$
  & yes
  & yes
  & material empirical \\
\hline
\end{tabularx}
\caption{Observers at each level of the chain.}
\label{tab:layers}
\end{table}

This yields a criterion for Norton's standard of admissible inexactness. At LIGO, two
templates that differ by less than the resolution of the structured data model cannot be
told apart, and in the noise geometry \eqref{eq:inner} this is the condition
\begin{equation}
  (\delta h\,|\,\delta h) < 1 ,
  \label{eq:indist}
\end{equation}
equivalently, that the signal-weighted errors in phase and logarithmic amplitude be smaller
than $1/\rho$ \citep[Eqs.~5, 9]{Lindblom:2008}.\footnote{Here I depart in part from
\citet[\S7]{curiel2020schematizingobserverepistemiccontent}, for whom the tolerance of an
identification is pragmatically chosen. At LIGO the noise geometry fixes the metric in which
templates are compared, for a given signal; the threshold, here one standard deviation,
remains conventional.} For GW150914, $\lambda/D\sim10^{-20}$--$10^{-19}$, while
$1/\rho\approx0.04$ \citep{LIGO2016}: whatever power of $\lambda/D$ the corrections in
\eqref{eq:identity} carry, they lie below the resolution of the detector by many orders of
magnitude.\footnote{Suppose that the leading correction is of first order in $\lambda/D$.
The demotion then fails only for $D\lesssim r_*\sim\rho\lambda$, which for GW150914, with a
reduced wavelength of a few hundred kilometres in the most sensitive band, is of order
$10^7$~m: for this observer and this signal, ``infinity'' begins at roughly the size of the
Earth, a precise version of the ``finite infinity'' of \citet{Ellis:1984}.} I therefore
propose the following criterion, the special case of material support
(\S\ref{sec:neutralisation}) for idealisations: \emph{a quantity defined by an idealisation
is materially supported if, in the domain of a grounded schematised observer, it can be
demoted to an approximation whose error is below the resolution fixed by the structured
data model.} This gives precise content to the informal justification of asymptotic notions
by \citet{Gomes:2023xda}, for whom they are warranted when their differences from
finite-distance values are smaller than the experimental error bars. Support is per
quantity. At LIGO $\psi_4^0$ is supported through link (A), and every admissible observer
yields the same verdict; the isolated source is supported through link (B) on each occasion
on which $E$ is fixed and the identification succeeds, and its support is as specific to
the event as the split is.

In this role the idealisation is indispensable. For Norton, ``mere dispensability is the
best case'' \citep[p.~226]{Norton:2012}, since the approximation already delivers what the
idealisation tells us about the target. For the description of the target this may be so;
for the claim it fails. Without the asymptotic definition, what LIGO registers is a local
gravitational effect; without the isolated source, it is a wave of no source in particular
(\S\ref{sec:fields}).

\section{Conclusions}
\label{sec:conclusions}

I asked what is detected when LIGO detects a gravitational wave emitted by the
merger of two black holes. What the apparatus registers is the in-band gravitational
contribution to the length of its arms, $(\Delta L/L)_{\mathrm{in}}$, which is
identified with the data within the tolerance of the detector and the noise geometry.
This contribution counts as a gravitational wave from this merger because two links
carry the definition of the theory to it: link (A), fixed by the theory and secured
by scale, carries what a gravitational wave is, the radiation field $\psi_4^0$ at
null infinity; link (B), secured by the signal--environment split, carries what it
is a wave of, a binary whose masses, spins and distance are parameters of a spacetime
in which it is alone.

The formal theory, even with a schematised observer stated in its own terms, therefore
does not saturate the empirical meaning of ``gravitational wave''. Freely falling
masses obeying geodesic deviation suffice for an idealised interferometer; at LIGO the
term applies to the apparatus with its formal meaning only together with the tolerance
and the signal--environment split. Built into the construction of the data, as the
empiricist does, the split leaves a meaning that is that of an isolated binary and a
noiseless detector, and evidence for a variation of the arms of the form of a template.
Built into the claim, it carries the formal meaning of the term into the apparatus: the
semantic view is preserved, but the division of labour of the standard view is given up.

The meaning of ``gravitational wave'' at LIGO thus comes in three layers: the formal
meaning given by the theory, the formal empirical meaning given by a formal schematised
observer, and the material empirical meaning given by the full schematised observer
$(S_{\mathrm f},E)$. The split belongs to this last layer, since the theory states no
bound on the environment. The tolerance is neutralised by invariance, but it grounds
material empirical meaning on the observers that actually secure the conditions of the
claim, and this is what separates it from a family of conditionals that no observer
instantiates.

Neutralisation by invariance also gives content to a notion of scale: the dimensionless
ratios in which the theory states its corrections, $d/D$, $\lambda/D$, $L/\lambda$ and
$f_B/f$, taken together with the tolerance of a grounded observer. Scale belongs neither
to the formalism alone nor to practice alone, and it is available wherever the theory
bounds its corrections, and only there; the in-band environment has no scale, and its
treatment remains specific to each event. What scale delivers is shown by null infinity:
for GW150914 the demotion of $\psi_4^0$ fails only within a distance of the order of
the size of the Earth, so that for this observer and this signal infinity begins there.

Finally, an idealisation removes a condition of the target, and with it the methodology
that a claim under that condition would require; this is what allows it to carry a
definition whose content is the same for every observer. It acquires material empirical
meaning only through demotion: by scale for the wave at null infinity, and by the
signal--environment split for the isolated source. In this role, against Norton, the
idealisation is indispensable: without the asymptotic definition, what LIGO registers is
a local gravitational effect, and without the isolated source, a wave of no source in
particular.

\begin{bmhead}[Acknowledgments.]

I would like to thank the Utrecht Philosophy of Astronomy \& Cosmology (UPAC) research group, and especially Niels Martens, for valuable feedback on an earlier draft of this paper. I would like to thank Anastasiia Lazutkina for introducing me to the idea of \emph{schematizing the observer} and Erik Curiel's work.

This project has received funding from the European Union’s Horizon Europe ERC programme (ERC Starting Grant Agreement No 101076402 -- COSMO-MASTER). Views and opinions expressed are however those of the author(s) only and do not necessarily reflect those of the European Union or the European Research Council Executive Agency (granting authority). Neither the European Union nor the granting authority can be held responsible for them.
\end{bmhead}

\bibliographystyle{psalike}
\bibliography{citations} 

\end{document}